\pdfoutput=1
\documentclass{article}
\PassOptionsToPackage{dvipsnames}{xcolor}
\usepackage{main,times}
\usepackage[T1]{fontenc}
\usepackage{amsmath,amssymb,amsthm,mathtools,bm}
\usepackage{xcolor,booktabs,tabularx,array,multirow,graphicx}
\usepackage[skins]{tcolorbox}
\usepackage{microtype,xurl,enumitem,tikz,pgfplots}
\pgfplotsset{compat=1.18}
\usetikzlibrary{arrows.meta,calc,positioning}
\usepackage{hyperref}
\hypersetup{colorlinks=true,allcolors=purple,
 pdftitle={Weight-Space Response Oracles: Generalizing Program Equilibrium from Code to Neural Weights},
 pdfauthor={Yue Lin, Baoxiang Wang, Wenhao Li, Shaokui Wei, Shuhui Zhu, Ang Li, Hongyuan Zha}}
\definecolor{abstractbg}{RGB}{250,240,240}
\definecolor{ink}{HTML}{184973}
\definecolor{risk}{HTML}{B43E21}
\definecolor{safe}{HTML}{057465}
\renewenvironment{abstract}{\begin{tcolorbox}[enhanced,colback=abstractbg,colframe=purple,
 coltitle=purple,colbacktitle=abstractbg,boxrule=0.2pt,arc=2mm,titlerule=0pt,
 left=10pt,right=10pt,top=4pt,bottom=8pt,fonttitle=\bfseries\large,
 title=Abstract,halign title=center]}{\end{tcolorbox}}
\newtheorem{theorem}{Theorem}

\theoremstyle{definition}
\newtheorem{definition}[theorem]{Definition}
\newtheorem{example}{Example}
\newtheorem*{remark}{Remark}
\newcounter{alg}
\newcommand{\Reg}{\mathcal R}
\newcommand{\eps}{\varepsilon}
\title{\centering\color{purple}\fontsize{11.5pt}{15pt}\selectfont
Weight-Space Response Oracles:\\
Generalizing Program Equilibrium from Code to Neural Weights}
\author{%
\begin{minipage}{\dimexpr\textwidth-2\tabcolsep\relax}\centering
{\normalfont\normalsize
Yue Lin$^{1}$,\quad Baoxiang Wang$^{1,2}$,\quad Wenhao Li$^{3}$,\quad Shaokui Wei$^{4}$,\\[2pt]
Shuhui Zhu$^{5,2}$,\quad Ang Li$^{6}$,\quad Hongyuan Zha$^{1}$}\\[6pt]
{\normalfont\small
$^{1}$The Chinese University of Hong Kong, Shenzhen \qquad $^{2}$Vector Institute\\[1.5pt]
$^{3}$Tongji University \qquad $^{4}$Shanghai University of Finance and Economics\\[1.5pt]
$^{5}$University of Waterloo \qquad $^{6}$Donghua University}
\end{minipage}\vspace{6pt}}
\date{}
\iclrfinalcopy
\begin{document}
\maketitle

\begin{abstract}
Action-level equilibria often trap self-interested agents in inefficient outcomes, and querying a large language model (LLM) at every step inherits these incentives at repeated inference cost. Committing to inspectable programs, as in \emph{Code as Policy} and \emph{program equilibrium}, sustains cooperation via pre-play inspection without per-step model calls, yet symbolic code grows unwieldy, generalizes poorly to unseen states, and resists direct numerical optimization. We propose \emph{Weights as Policy}, where agents commit to neural architectures and parameters, and introduce \emph{Weight-Space Response Oracles} (WSRO) to synthesize and edit neural policies against disclosed opponent mixtures. To analyze many-to-one commitments, our \emph{Function Equilibrium} framework pairs each submission's executed policy with an explicit reader: functionally identical encodings can still trigger strategic deviations unless inspection is representation-invariant. Restricting to feedforward ReLU networks enables exact white-box semantic verification via mixed-integer linear programming (MILP), collapsing Function Equilibrium to function space.
\end{abstract}

\section{Introduction}\label{sec:intro}

In standard strategic games, players choose actions directly, and a Nash equilibrium requires that no player can gain by changing its action while others hold theirs fixed \citep{nash1950equilibrium}. Because players cannot condition their choices on one another's commitments, equilibrium play often settles on inefficient outcomes even when mutually beneficial coordination exists. Querying a large language model (LLM) to output an action at every step remains bound by these action-level incentives while requiring repeated model calls.

Committing to an executable program instead brings two advantages. First, under \emph{Code as Policy}, an LLM writes a reusable rule once and the agent runs it without querying the model at every step, while other agents can inspect the code \citep{sistla2025evaluating,hennes2026csro,lin2025pcp}. For example, \emph{Code-Space Response Oracles} (CSRO) \citep{hennes2026csro} generate executable code responses to a mixture of policies (Section~\ref{sec:related}). Second, inspection \emph{after commitment} can sustain better equilibria. In \emph{program equilibrium} \citep{tennenholtz2004program}, players submit programs simultaneously; each can read the other's code before acting, and neither can switch afterward. Holding an opponent's program fixed no longer holds its action fixed: replacing one's submission can change the opponent's response, making mutually beneficial outcomes self-enforcing.

Simple conditional rules take only a line of code, yet more complex policies pose three practical challenges.
(1)~\emph{Representational Efficiency.} In rich or continuous state spaces, capturing how state variables and contingencies interact requires a rapidly growing number of explicit branches, even when every edge case is known.
(2)~\emph{Generalization.} Control flow that succeeds on every tested state can still fail on previously unseen states of the same environment.
(3)~\emph{Optimizability.} Returns from play can rank candidate programs, but they provide no direct gradient for deciding which conditions to add or which branches to rewrite.

Neural policies can represent complex behavior compactly and learn features that help an agent act in previously unseen states. Policy gradients let the agent continue refining the same weights as it gathers experience \citep{christianos2020shared,lowe2017multiagent}. Replacing source code with parameter matrices, however, makes inspectability less obvious.

A matrix of numbers that a human finds opaque may still be informative to another AI. Recurrent agents can learn to respond directly to an opponent's weights \citep{morozov2026emergence}. Early work on \emph{weight-space programming} shows that LLMs can sometimes read, write and edit the weights of small networks \citep{takehi2026wsp,goworek2026replicating}. In this sense, \emph{transparency is observer-relative}.

We propose \emph{Weights as Policy} and instantiate policy search in this space via \emph{Weight-Space Response Oracles} (WSRO). Given a mixture over disclosed opponent policies, an LLM proposes or edits neural network weights before both players commit simultaneously to their architectures and weights. This paper studies the equilibria that arise when agents can inspect and respond to one another's neural policies.

% The original Figure 1 is the manuscript's conceptual map.
% Preserve the directed path through code, then merge both representations.
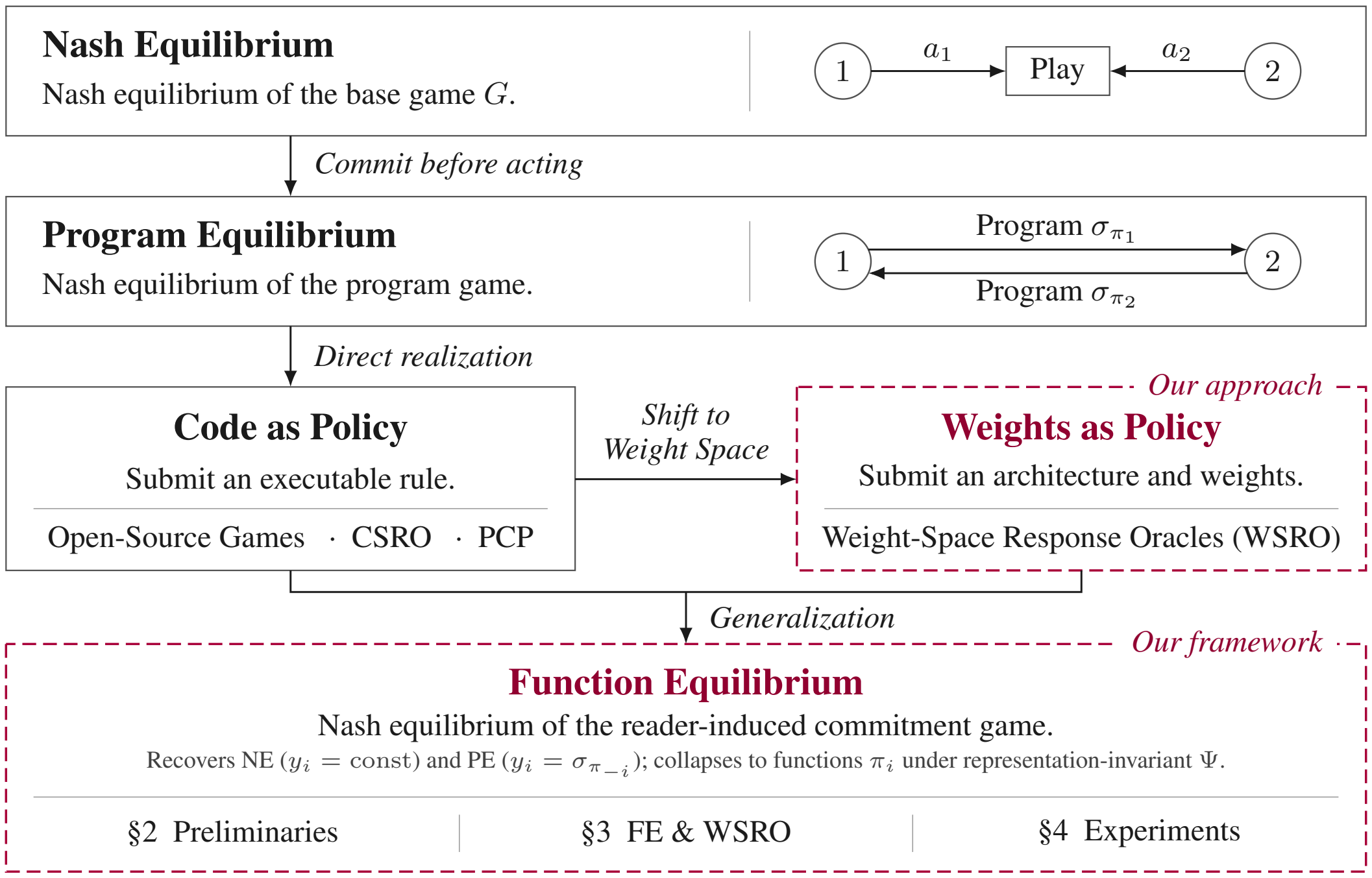
\begin{figure}[t]
\centering
\begingroup
% Inherit the paper's Times roman family. Keep TeX math and monospaced code.
\definecolor{mapInk}{gray}{0.10}
\definecolor{mapRule}{gray}{0.32}
% Reserve the manuscript's title colour for the two contributions.
\colorlet{mapAccent}{purple!76!black}
\colorlet{mapOutline}{purple!88!black}
\def\maptext{\normalfont\rmfamily\small}
\def\maphead{\normalfont\rmfamily\bfseries\fontsize{11}{12.5}\selectfont}
\def\mapnote{\normalfont\rmfamily\footnotesize}
\begin{tikzpicture}[x=1cm,y=-1cm,
  every node/.style={font=\maptext,text=mapInk,inner sep=0pt,outer sep=0pt},
  frame/.style={draw=mapRule,line width=.42pt},
  proposed/.style={draw=mapOutline,line width=.65pt,
                   dash pattern=on 4pt off 2pt},
  attribution/.style={anchor=east,fill=white,text=mapAccent,
                      font=\maptext\itshape,inner xsep=4pt,inner ysep=.7pt},
  edge/.style={draw=mapInk,line width=.55pt,-{Latex[length=4.7pt,width=3.8pt]}},
  player/.style={circle,draw=mapRule,minimum size=5.7mm,line width=.45pt},
  aside/.style={font=\maptext\itshape,anchor=west},
  hairline/.style={draw=black!38,line width=.3pt}]
% Base action game and inspectable program game.
\draw[frame] (0,0) rectangle (13.86,1.32);
\node[font=\maphead,anchor=west] at (.37,.42) {Nash Equilibrium};
\node[anchor=west] at (.37,.92) {Nash equilibrium of the base game $G$.};
\draw[hairline] (7.58,.25) -- (7.58,1.07);
\node[player] (p1) at (8.53,.66) {$1$};
\node[player] (p2) at (12.91,.66) {$2$};
\node[frame,inner xsep=7pt,
  inner ysep=3pt,font=\maptext] (act) at (10.72,.66) {Play};
\draw[edge] (p1) -- (act) node[midway,above=3pt] {$a_1$};
\draw[edge] (p2) -- (act) node[midway,above=3pt] {$a_2$};
\draw[edge] (2.90,1.32) -- (2.90,1.94);
\node[aside] at (3.14,1.63) {Commit before acting};

\draw[frame] (0,1.94) rectangle (13.86,3.26);
\node[font=\maphead,anchor=west] at (.37,2.36) {Program Equilibrium};
\node[anchor=west] at (.37,2.86) {Nash equilibrium of the program game.};
\draw[hairline] (7.58,2.19) -- (7.58,3.01);
\node[player] (s1) at (8.53,2.60) {$1$};
\node[player] (s2) at (12.91,2.60) {$2$};
\draw[edge] (s1.25) -- (s2.155)
 node[midway,above=2pt,font=\maptext] {Program $\sigma_{\pi_1}$};
\draw[edge] (s2.205) -- (s1.335)
 node[midway,below=2pt,font=\maptext] {Program $\sigma_{\pi_2}$};
\draw[edge] (2.90,3.26) -- (2.90,3.88);
\node[aside] at (3.14,3.57) {Direct realization};

% Two inspectable commitment paradigms: Code as Policy and Weights as Policy.
\draw[frame] (0,3.88) rectangle (5.80,5.75);
\draw[proposed] (8.06,3.88) rectangle (13.86,5.75);
\node[attribution] at (13.56,3.88) {Our approach};
\node[font=\maphead] at (2.90,4.32) {Code as Policy};
\node[font=\maphead,text=mapAccent] at (10.96,4.32) {Weights as Policy};
\node at (2.90,4.81) {Submit an executable rule.};
\node at (10.96,4.81) {Submit an architecture and weights.};
\draw[hairline] (.28,5.12) -- (5.52,5.12);
\draw[hairline] (8.34,5.12) -- (13.58,5.12);
\node[font=\mapnote] at (2.90,5.44) {Open-Source Games \enspace\textperiodcentered\enspace CSRO \enspace\textperiodcentered\enspace PCP};
\node[font=\mapnote] at (10.96,5.44) {Weight-Space Response Oracles (WSRO)};
\draw[edge] (5.80,4.82) -- (8.06,4.82)
  node[midway,above=4pt,align=center,font=\maptext\itshape] {Shift to\\Weight Space};

% Both are eligible binding representations in the induced game.
\draw[draw=mapInk,line width=.55pt]
  (2.90,5.75) -- (2.90,5.97) -- (10.96,5.97) -- (10.96,5.75);
\draw[edge] (6.93,5.97) -- (6.93,6.50)
  node[midway,aside,xshift=6.8pt] {Generalization};
\draw[proposed] (0,6.50) rectangle (13.86,8.82);
\node[attribution] at (13.56,6.50) {Our framework};
\node[font=\maphead,text=mapAccent] at (6.93,6.92) {Function Equilibrium};
\node at (6.93,7.36) {Nash equilibrium of the reader-induced commitment game.};
\node[font=\normalfont\rmfamily\scriptsize,text=black!75] at (6.93,7.74) {Recovers NE ($y_i=\mathrm{const}$) and PE ($y_i=\sigma_{\pi_{-i}}$); collapses to functions $\pi_i$ under representation-invariant $\Psi$.};
\draw[hairline] (.28,8.06) -- (13.58,8.06);
\foreach \xx in {4.62,9.24} \draw[hairline] (\xx,8.24) -- (\xx,8.62);
\foreach \xx/\secname/\topic in {2.31/prelim/Preliminaries,6.93/protocol/FE \& WSRO,11.55/weights/Experiments}{
  \node[font=\maptext] at (\xx,8.43) {\hyperref[sec:\secname]{\textcolor{mapInk}{\S\ref*{sec:\secname}\enspace\topic}}};
}
\end{tikzpicture}
\endgroup
\caption{Relationship among Nash, Program, and Function Equilibrium, and our shift from code to neural weights. Dashed outlines mark our contributions. Nash Equilibrium is the Nash equilibrium of the base game $G$; Program Equilibrium is the Nash equilibrium of the program game, where code inspects code before play (e.g., open-source games, CSRO, and PCP \citep{sistla2025evaluating,hennes2026csro,lin2025pcp}). Our \emph{Weights as Policy} and WSRO generalize commitments to neural weights, while \emph{Function Equilibrium} is the Nash equilibrium of the reader-induced commitment game, recovering NE ($y_i=\mathrm{const}$) and PE ($y_i=\sigma_{\pi_{-i}}$) as special cases and collapsing to policy-function space whenever the reader $\Psi$ is representation-invariant.}
\label{fig:framework}
\end{figure}

As summarized in Figure~\ref{fig:framework}, two submissions (whether symbolic programs or neural weight arrays) can agree on every input yet fail to be strategically equivalent: a partner may read them differently, giving a player an incentive to change only how it represents its policy. Our \emph{Function Equilibrium} (FE) framework separates the rule an agent executes from the information its partner extracts. At an FE no player can gain by replacing its submission, taking into account how others would interpret the replacement.

Our main contributions are twofold:
\begin{itemize}[leftmargin=1.4em,itemsep=2pt,topsep=3pt,parsep=0pt]
\item \textbf{Weights as Policy and WSRO (Sections~\ref{sec:protocol} and~\ref{sec:weights}, Appendix~\ref{app:empirical}).} We generalize open-source policy commitments from symbolic code to feedforward ReLU weights, and introduce \emph{Weight-Space Response Oracles} (WSRO) to synthesize and edit neural policies against disclosed opponent mixtures. Experiments with frontier LLMs show that models can synthesize conditional reciprocal weights, apply targeted parameter edits in continuous multi-agent control (with post-synthesis parameter optimization outperforming code-space baselines), and exhibit encoding-sensitive misreadings under raw-weight inspection.
\item \textbf{Function Equilibrium and White-Box Semantic Verification (Sections~\ref{sec:protocol} and~\ref{sec:replay}).} We formulate \emph{Function Equilibrium} (FE) for commitments with many-to-one representations (code or neural weights), coupling each submission's executed conditional policy with an explicit reader. Focusing on ReLU networks, we instantiate exact representation-invariant semantic verification via mixed-integer linear programming inside the inspection sandbox, empirically eliminating representation-induced regret across all tested network widths.
\end{itemize}

\section{Preliminaries}\label{sec:prelim}

We briefly review classical program equilibrium, the provability-logic construction of FairBot via L\"ob's theorem alongside CliqueBot, how prior open-source game models factor inspection into an explicit \emph{reader} stage, and their symbolic realization as \emph{Code as Policy}.

\paragraph{Normal-form games and Program Equilibrium.}
Consider a two-player base game with action sets $A_1,A_2$ and payoff functions $u_i:A_1\times A_2\to\mathbb R$,
\[
 G=(A_1,A_2,u_1,u_2).
\]
In the base game, player $i$ chooses an action $a_i\in A_i$ directly. In the program game \citep{tennenholtz2004program}, each player $i$ chooses a policy $\pi_i$ and simultaneously commits to its source-code representation $\sigma_{\pi_i}$. Each program maps the opponent's source code to a valid action in $A_i$,
\[
 a_1=\pi_1(\sigma_{\pi_2}),\qquad a_2=\pi_2(\sigma_{\pi_1}),
\]
inducing the program-game payoff functions
\begin{equation}
 U_i(\sigma_{\pi_1},\sigma_{\pi_2})=u_i\bigl(\pi_1(\sigma_{\pi_2}),\,\pi_2(\sigma_{\pi_1})\bigr).
 \label{eq:program}
\end{equation}
A \emph{program equilibrium} is a Nash equilibrium of this induced game. Holding $\sigma_{\pi_2}$ fixed no longer fixes player~2's action: if player~1 switches from $\sigma_{\pi_1}$ to $\sigma'_{\pi_1'}$, player~2 executes $\pi_2(\sigma'_{\pi_1'})$ instead of $\pi_2(\sigma_{\pi_1})$. This marks the shift from \emph{strategic interaction between actions} to \emph{strategic interaction between algorithms}.

\paragraph{Provability logic, L\"ob's theorem, FairBot, and CliqueBot.}
To illustrate how programs sustain cooperation in a symmetric one-shot prisoner's dilemma with payoffs $T>R>P>S$ ($T$ for exploiting a cooperator, $R$ for mutual cooperation, $P$ for mutual defection, and $S$ for being exploited), \citet{barasz2014robust} construct \emph{modal agents} that reason about each other's behavior inside a formal system such as Peano Arithmetic ($\mathrm{PA}$). Using G\"odel numbering to represent programs and statements inside $\mathrm{PA}$, write $\mathrm{PA}\vdash\varphi$ when sentence $\varphi$ is provable (derivable) in $\mathrm{PA}$, and let $\Box\varphi$ denote the formal sentence ``$\varphi$ is provable in $\mathrm{PA}$'' encoded inside $\mathrm{PA}$ itself. \textbf{L\"ob's theorem} \citep{lob1955solution} establishes that for any sentence $\varphi$,
\begin{equation}
 \text{if } \mathrm{PA}\vdash(\Box\varphi\to\varphi),
 \qquad\text{then } \mathrm{PA}\vdash\varphi.
 \label{eq:lob}
\end{equation}
Intuitively, if the formal system can prove ``whenever $\varphi$ is provable, $\varphi$ is true,'' then $\varphi$ is already provable.

Applying \eqref{eq:lob}, \emph{FairBot} \citep{barasz2014robust} inspects its opponent's code $\sigma_{\pi_{-i}}$, searches for a $\mathrm{PA}$ proof that the opponent policy $\pi_{-i}$ cooperates against FairBot's code $\sigma_{\mathrm{FairBot}}$, and cooperates if and only if such a proof exists:
\begin{equation}
 \mathrm{FairBot}(\sigma_{\pi_{-i}})=
 \begin{cases}
  C, & \text{if } \mathrm{PA}\vdash\bigl(\pi_{-i}(\sigma_{\mathrm{FairBot}})=C\bigr),\\
  D, & \text{otherwise.}
 \end{cases}
 \label{eq:fairbot}
\end{equation}
When two FairBots meet, each appears to wait for a proof about the other. Let $\varphi$ be the sentence $\mathrm{FairBot}_1(\sigma_{\mathrm{FairBot}_2})=C\wedge\mathrm{FairBot}_2(\sigma_{\mathrm{FairBot}_1})=C$. By \eqref{eq:fairbot}, if $\mathrm{PA}$ proves $\varphi$, then both proof searches succeed and both FairBots output $C$; hence $\mathrm{PA}\vdash(\Box\varphi\to\varphi)$. L\"ob's theorem \eqref{eq:lob} then yields $\mathrm{PA}\vdash\varphi$, certifying mutual cooperation (payoff $R$) without requiring identical syntax. Moreover, FairBot never cooperates against an unconditional defector (assuming consistency of $\mathrm{PA}$), making $(\sigma_{\mathrm{FairBot}},\sigma_{\mathrm{FairBot}})$ a robust program equilibrium. Later work bounds proof lengths via the parametric bounded L\"ob's theorem \citep{critch2019parametric} or replaces formal theorem proving with randomized simulation of the opponent's code \citep{oesterheld2019robust,cooper2025characterising}.

By contrast, the earlier syntactic-matching construction known as \emph{CliqueBot} \citep{tennenholtz2004program,barasz2014robust} checks exact string equality $\sigma_{\pi_{-i}}=\sigma_{\pi_i}$, cooperating if the opponent's source code matches identically and defecting otherwise. Mutual CliqueBot is a program equilibrium with payoff $R$ (deviating to defection breaks equality and pays $P<R$), yet exact string matching is syntactically brittle: renaming a variable or adding a comment changes $\sigma_{\pi_i}$ and breaks cooperation even when the executed policy $\pi_i$ is unchanged.

% Flowchart of the commitment and reader pipeline in open-source games.
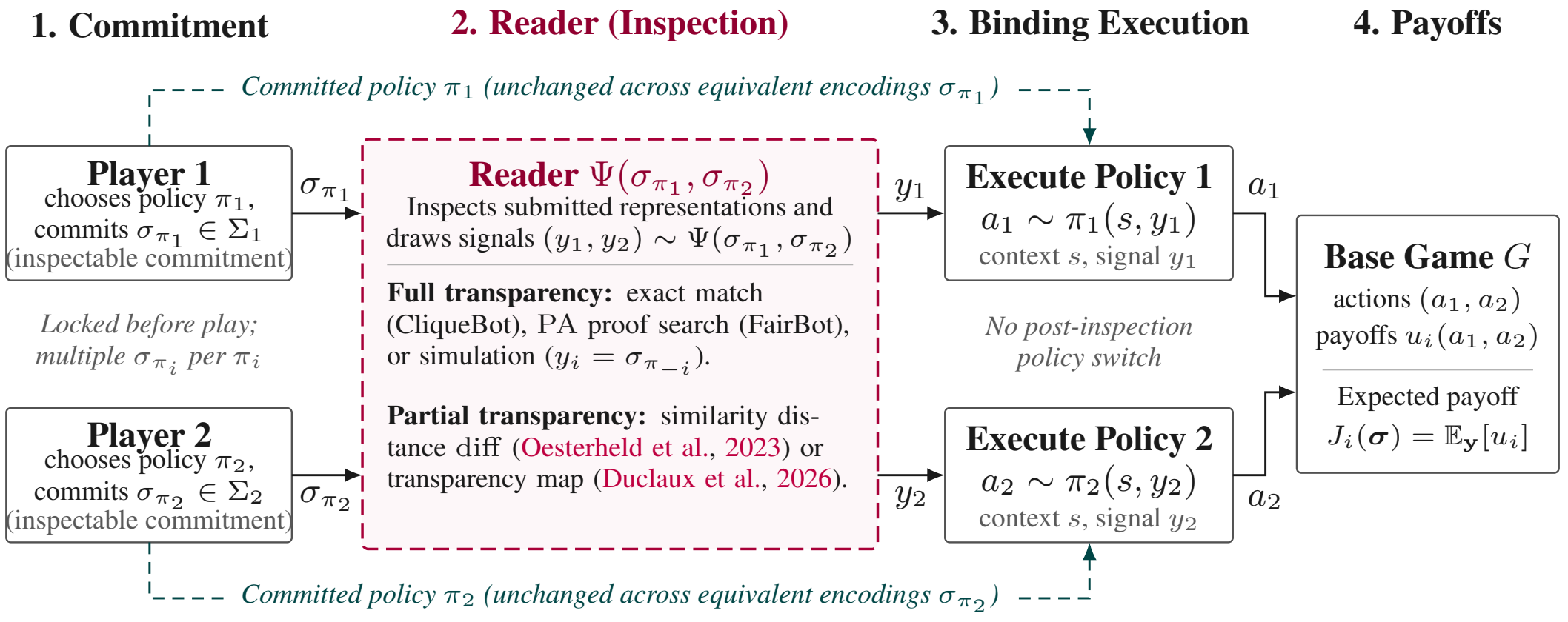
\begin{figure}[t]
\centering
\begingroup
\definecolor{pipeInk}{gray}{0.10}
\definecolor{pipeRule}{gray}{0.32}
\colorlet{pipeAccent}{purple!76!black}
\colorlet{pipeOutline}{purple!88!black}
\colorlet{execTone}{teal!55!black}
\def\pipetext{\normalfont\rmfamily\footnotesize}
\def\pipehead{\normalfont\rmfamily\bfseries\small}
\def\pipenote{\normalfont\rmfamily\scriptsize}
\begin{tikzpicture}[x=1cm,y=-1cm,
  every node/.style={font=\pipetext,text=pipeInk,inner sep=0pt,outer sep=0pt},
  box/.style={draw=pipeRule,line width=.45pt,rounded corners=1.2pt,fill=white},
  readerbox/.style={draw=pipeOutline,line width=.65pt,dash pattern=on 4pt off 2pt,
                    rounded corners=1.5pt,fill=purple!3},
  edge/.style={draw=pipeInk,line width=.55pt,-{Latex[length=4.5pt,width=3.6pt]}},
  execedge/.style={draw=execTone,line width=.55pt,densely dashed,
                   -{Latex[length=4.5pt,width=3.6pt]}},
  hairline/.style={draw=black!30,line width=.3pt}]

% Stage headings
\node[font=\pipehead] at (1.28,0.00) {1. Commitment};
\node[font=\pipehead,text=pipeAccent] at (5.48,0.00) {2. Reader (Inspection)};
\node[font=\pipehead] at (9.68,0.00) {3. Binding Execution};
\node[font=\pipehead] at (12.69,0.00) {4. Payoffs};

% Stage 1: Simultaneous commitment
\draw[box] (0.00,1.08) rectangle (2.55,2.28);
\node[font=\pipehead] at (1.28,1.35) {Player 1};
\node[font=\pipenote,align=center] at (1.28,1.72) {chooses policy $\pi_1$,\\commits $\sigma_{\pi_1}\in\Sigma_1$};
\node[font=\pipenote,text=black!65] at (1.28,2.10) {(inspectable commitment)};

\draw[box] (0.00,3.42) rectangle (2.55,4.62);
\node[font=\pipehead] at (1.28,3.69) {Player 2};
\node[font=\pipenote,align=center] at (1.28,4.06) {chooses policy $\pi_2$,\\commits $\sigma_{\pi_2}\in\Sigma_2$};
\node[font=\pipenote,text=black!65] at (1.28,4.44) {(inspectable commitment)};

\node[font=\pipenote\itshape,text=black!65,align=center] at (1.28,2.85)
  {Locked before play;\\multiple $\sigma_{\pi_i}$ per $\pi_i$};

% Stage 2: Reader
\draw[readerbox] (3.18,1.02) rectangle (7.78,4.68);
\node[font=\pipehead,text=pipeAccent] at (5.48,1.36) {Reader $\Psi(\sigma_{\pi_1},\sigma_{\pi_2})$};
\node[font=\pipenote,align=center] at (5.48,1.80)
  {Inspects submitted representations and\\draws signals $(y_1,y_2)\sim\Psi(\sigma_{\pi_1},\sigma_{\pi_2})$};
\draw[hairline] (3.40,2.14) -- (7.56,2.14);
\node[font=\pipenote,align=left,anchor=north west,text width=4.16cm] at (3.40,2.30)
  {\textbf{Full transparency:} exact match (CliqueBot), $\mathrm{PA}$ proof search (FairBot), or simulation ($y_i=\sigma_{\pi_{-i}}$).\\[6pt]
   \textbf{Partial transparency:} similarity distance $\mathrm{diff}$ \citep{oesterheld2023similarity} or transparency map \citep{duclaux2026formalization}.};

% Stage 3: Binding Execution
\draw[box] (8.38,1.08) rectangle (10.95,2.28);
\node[font=\pipehead] at (9.67,1.38) {Execute Policy 1};
\node at (9.67,1.74) {$a_1 \sim \pi_1(s, y_1)$};
\node[font=\pipenote,text=black!65] at (9.67,2.08) {context $s$, signal $y_1$};

\draw[box] (8.38,3.42) rectangle (10.95,4.62);
\node[font=\pipehead] at (9.67,3.72) {Execute Policy 2};
\node at (9.67,4.08) {$a_2 \sim \pi_2(s, y_2)$};
\node[font=\pipenote,text=black!65] at (9.67,4.42) {context $s$, signal $y_2$};

\node[font=\pipenote\itshape,text=black!65,align=center] at (9.67,2.85)
  {No post-inspection\\policy switch};

% Stage 4: Base Game and Payoffs
\draw[box] (11.52,1.70) rectangle (13.86,4.00);
\node[font=\pipehead] at (12.69,2.06) {Base Game $G$};
\node[font=\pipenote] at (12.69,2.46) {actions $(a_1,a_2)$};
\node[font=\pipenote] at (12.69,2.78) {payoffs $u_i(a_1,a_2)$};
\draw[hairline] (11.75,3.08) -- (13.63,3.08);
\node[font=\pipenote,align=center] at (12.69,3.52) {Expected payoff\\[2pt]$J_i(\boldsymbol\sigma)=\mathbb E_{\mathbf y}[u_i]$};

% Inspection channel arrows (middle)
\draw[edge] (2.55,1.68) -- (3.18,1.68) node[midway,above=3pt] {$\sigma_{\pi_1}$};
\draw[edge] (2.55,4.02) -- (3.18,4.02) node[midway,below=3pt] {$\sigma_{\pi_2}$};
\draw[edge] (7.78,1.68) -- (8.38,1.68) node[midway,above=3pt] {$y_1$};
\draw[edge] (7.78,4.02) -- (8.38,4.02) node[midway,below=3pt] {$y_2$};

% Action arrows to base game
\draw[edge] (10.95,1.68) -- (11.24,1.68) |- (11.52,2.42);
\node at (11.24,1.46) {$a_1$};
\draw[edge] (10.95,4.02) -- (11.24,4.02) |- (11.52,3.28);
\node at (11.24,4.24) {$a_2$};

% Execution channel arrows (top and bottom bypass)
\draw[execedge] (1.28,1.08) -- (1.28,0.58) -- (9.67,0.58) -- (9.67,1.08);
\node[font=\pipenote\itshape,text=execTone,fill=white,inner xsep=4pt] at (5.48,0.58)
  {Committed policy $\pi_1$ (unchanged across equivalent encodings $\sigma_{\pi_1}$)};

\draw[execedge] (1.28,4.62) -- (1.28,5.12) -- (9.67,5.12) -- (9.67,4.62);
\node[font=\pipenote\itshape,text=execTone,fill=white,inner xsep=4pt] at (5.48,5.12)
  {Committed policy $\pi_2$ (unchanged across equivalent encodings $\sigma_{\pi_2}$)};

\end{tikzpicture}
\endgroup
\caption{The general commitment and reader pipeline in open-source games. Each player chooses a conditional policy $\pi_i$ and commits to a representation $\sigma_{\pi_i}\in\Sigma_i$. A fixed reader $\Psi$ inspects $(\sigma_{\pi_1},\sigma_{\pi_2})$ to draw signals $(y_1,y_2)\sim\Psi(\sigma_{\pi_1},\sigma_{\pi_2})$ (in FairBot \eqref{eq:fairbot}, this inspection is the proof search of L\"ob's theorem and $y_i\in\{0,1\}$ indicates whether the proof succeeds), after which each player executes its locked policy $a_i\sim\pi_i(s,y_i)$ in $G$. Replacing $\sigma_{\pi_1}$ with an equivalent encoding leaves $\pi_1$ unchanged yet can still alter $y_2$ and player~2's action $a_2$.}
\label{fig:reader_pipeline}
\end{figure}

\paragraph{The reader pipeline: factoring inspection out of execution.}
FairBot, CliqueBot, and simulation-based bots all share a two-stage structure: an \emph{inspection step} examines the opponent's submission to produce a signal $y_i$, and an \emph{action rule} maps $y_i$ to a play decision (cooperate if $y_i=1$, else defect). Concretely, in FairBot \eqref{eq:fairbot}, the reader's inspection step is precisely the $\mathrm{PA}$ proof-search process underlying L\"ob's theorem \eqref{eq:lob}, and $y_i\in\{0,1\}$ indicates whether that proof succeeds ($y_i=1$) or fails ($y_i=0$); in CliqueBot or simulation bots, $y_i$ analogously indicates syntactic equality or a simulated outcome. Classical program games embed both stages inside one Turing-complete program $\sigma_{\pi_i}$.

In general, however, an agent's policy class may not be able to embed a formal theorem prover or full code parser inside its own execution \citep{oesterheld2023similarity}. Recent open-source game frameworks \citep{oesterheld2023similarity,duclaux2026formalization} therefore factor inspection into an explicit protocol stage, which we call the \emph{reader} (Figure~\ref{fig:reader_pipeline}). Play proceeds in four steps:
\begin{enumerate}[leftmargin=1.5em,itemsep=0pt,topsep=2pt,parsep=0pt]
 \item \emph{Simultaneous commitment:} each player chooses a conditional policy $\pi_i$ and commits to a locked representation $\sigma_{\pi_i}\in\Sigma_i$ (multiple representations may implement $\pi_i$). Write $\boldsymbol\sigma=(\sigma_{\pi_1},\ldots,\sigma_{\pi_n})\in\boldsymbol\Sigma=\prod_{j=1}^n\Sigma_j$.
 \item \emph{Reader ($\Psi:\boldsymbol\Sigma\to\Delta(\mathbf Y)$):} a fixed inspection mechanism evaluates $\boldsymbol\sigma$ and draws $\mathbf y=(y_1,\ldots,y_n)\sim\Psi(\boldsymbol\sigma)$ in $\mathbf Y=\prod_{j=1}^n Y_j$. Setting $y_i=\boldsymbol\sigma_{-i}$ recovers self-contained program games, while partial-transparency models use a similarity metric \citep{oesterheld2023similarity} or transparency map \citep{duclaux2026formalization}.
 \item \emph{Binding execution ($\pi_i:S\times Y_i\to\Delta(A_i)$):} each player executes $a_i\sim\pi_i(s,y_i)$ on state or context $s\in S$ and signal $y_i\in Y_i$, with no opportunity to switch policies after inspection.
 \item \emph{Payoff evaluation ($J_i:\boldsymbol\Sigma\to\mathbb R$):} the resulting actions determine base-game payoffs $u_i(a_1,\ldots,a_n)$ and expected commitment values $J_i(\boldsymbol\sigma)=\mathbb E_{\mathbf y}[u_i]$.
\end{enumerate}
Crucially, Figure~\ref{fig:reader_pipeline} separates the \emph{reader} $\Psi$ (part of the game protocol supplying $y_i$ before execution) from an offline \emph{equilibrium verifier} (checking whether any unilateral replacement $\sigma'_{\pi_i'}\in\Sigma_i$ improves $J_i$).

\paragraph{Code as Policy.}
Given the reader pipeline of Figure~\ref{fig:reader_pipeline}, suppose the reader returns a binary judgment $y\in\{0,1\}$ indicating whether the partner passes inspection. A conditional cooperator then reduces to the one-line Python action rule \texttt{return C if y else D}. Swapping the reader behind $y$ recovers syntactic matching (CliqueBot), formal provability (FairBot), simulation \citep{barasz2014robust,oesterheld2019robust}, or an LLM reading source code during play \citep{sistla2025evaluating}, while LLM-based code search frameworks such as CSRO and PCP \citep{hennes2026csro,lin2025pcp} synthesize executable code against disclosed opponent policies.

\section{Method}\label{sec:protocol}

We now present our framework in four parts: representing inspectable commitments as feedforward ReLU weights (Section~\ref{sec:wap}), formalizing Function Equilibrium over many-to-one representations (Section~\ref{sec:fe_def}), performing white-box semantic verification of ReLU policies via mixed-integer linear programming (Section~\ref{sec:readers}), and searching for neural commitments via Weight-Space Response Oracles (Section~\ref{sec:wsro}).

\subsection{Weights as Policy}\label{sec:wap}

We instantiate the reader pipeline of Figure~\ref{fig:reader_pipeline} in neural weight space, focusing throughout on feedforward ReLU networks as our concrete policy class. Crucially, our framework separates the roles of the LLM and the neural network across the pipeline: before play, an LLM writes or edits the ReLU neural network whose architecture and parameter tensors $\sigma_{\pi_i}\in\Sigma_i$ form player~$i$'s binding policy $\pi_i$, so execution during play runs a lightweight neural controller without per-step LLM calls; between commitment and execution, an LLM drives the inspection stage (the reader $\Psi$), combining comprehension, verification, sandbox execution, simulation, and behavioral prediction with exact white-box ReLU verification inside its sandbox (Section~\ref{sec:readers}). ReLU networks are chosen because they combine two essential properties: (i)~they compactly represent continuous-state policies in parameter space, and (ii)~every finite ReLU network computes an exact continuous piecewise-affine function \citep{serra2018bounding,sotoudeh2019computing}, making exact white-box semantic verification possible via mixed-integer linear programming.

As an illustrative example, keep the binary inspection signal $y\in\{0,1\}$ from Section~\ref{sec:prelim} and let the first output logit denote cooperation. A two-hidden-unit ReLU network directly implements the conditional reciprocity rule \texttt{return C if y else D}:
\begin{equation}
 x=(y,1)^\top,\quad W_1=\begin{pmatrix}1&0\\-1&1\end{pmatrix},\quad
 W_2=I_2,\qquad W_2\,\mathrm{ReLU}(W_1 x)=\binom{y}{1-y},
 \label{eq:submission}
\end{equation}
with zero biases and the larger logit selecting the action. Submitting weights directly represents conditional and continuous-state rules compactly while exposing those parameters to the reader for inspection.

Like source code, neural weight representations are many-to-one, and they further admit continuous families of exact symmetries even within a fixed architecture. Specifically, any hidden-unit permutation $P_0$ and positive diagonal scaling $D$ induce the reparameterization
\begin{equation}
 (W_1,b_1,W_2)\longmapsto
 (DP_0W_1,DP_0 b_1,W_2P_0^\top D^{-1}),
 \label{eq:symmetry}
\end{equation}
which leaves the output logits identical on every input by positive homogeneity of $\mathrm{ReLU}$, yet presents a different numerical array to the reader. Whenever the protocol permits variable hidden widths, a player can further insert pairs of hidden units whose output contributions cancel exactly.

\subsection{Function Equilibrium}\label{sec:fe_def}

For an $n$-player base game, extend each payoff function $u_i$ to policy profiles by taking the bounded expected return from play. Let $S$ denote the space of states or histories (a singleton in a one-shot game), $\Sigma_i$ the space of admissible representations, and $Y_i$ the space of inspection signals for player $i$, with $\boldsymbol\Sigma=\prod_{j=1}^n\Sigma_j$ and $\mathbf Y=\prod_{j=1}^n Y_j$.

Each submission $\sigma_{\pi_i}\in\Sigma_i$ binds player $i$ to its executed conditional policy $\pi_i:S\times Y_i\to\Delta(A_i)$, with no opportunity to switch policies after inspection. We write $\Sigma_i(\pi)\subseteq\Sigma_i$ for the set of all representations in $\Sigma_i$ that implement a given conditional policy $\pi$. Fixing $\Sigma_i$ and a joint reader law $\Psi:\boldsymbol\Sigma\to\Delta(\mathbf Y)$, a simultaneous submission profile $\boldsymbol\sigma=(\sigma_{\pi_1},\ldots,\sigma_{\pi_n})\in\boldsymbol\Sigma$ draws signals $\mathbf y\in\mathbf Y$ and induces the expected commitment payoff $J_i:\boldsymbol\Sigma\to\mathbb R$:
\begin{equation}
 \mathbf y\sim\Psi(\boldsymbol\sigma),\qquad
 \pi_i:S\times Y_i\to\Delta(A_i),\qquad
 J_i(\boldsymbol\sigma)=\mathbb E_{\mathbf y}\,u_i\bigl(\pi_1(\cdot,y_1),\ldots,\pi_n(\cdot,y_n)\bigr).
 \label{eq:execution}
\end{equation}
When inspection factors across players, each player's individual reader is a map $\psi_i:\boldsymbol\Sigma_{-i}\to\Delta(Y_i)$ observing opponents' representations $\boldsymbol\sigma_{-i}$; the joint formulation $\Psi$ also accommodates public comparators and shared randomness.

\begin{definition}[Function Equilibrium]\label{def:fe}
Define player $i$'s unilateral regret $\Reg_i:\boldsymbol\Sigma\to\mathbb R_{\geq 0}$ at a profile $\boldsymbol\sigma^*=(\sigma^*_{\pi_1^*},\ldots,\sigma^*_{\pi_n^*})$ by
\begin{equation}
 \Reg_i(\boldsymbol\sigma^*)=
 \sup_{\sigma'_{\pi_i'}\in\Sigma_i} J_i(\sigma'_{\pi_i'},\boldsymbol\sigma^*_{-i})
       -J_i(\boldsymbol\sigma^*).
 \label{eq:regret}
\end{equation}
A profile $\boldsymbol\sigma^*\in\boldsymbol\Sigma$ is a pure $\eps$-FE if $\Reg_i(\boldsymbol\sigma^*)\leq\eps$ for each player $i$. An FE has $\eps=0$. Every replacement $\sigma'_{\pi_i'}$ (whether changing the executed policy $\pi_i'$ or changing only the representation of $\pi_i^*$) induces a new draw from the joint reader law $\Psi$ at the changed profile.
\end{definition}

Definition~\ref{def:fe} is a Nash equilibrium \citep{nash1950equilibrium} of the commitment game induced by $\Psi$. It unifies prior regimes as special cases (Figure~\ref{fig:framework}): setting $y_1=\sigma_{\pi_2}$ and $y_2=\sigma_{\pi_1}$ recovers classical program equilibrium (a Nash equilibrium of the program game, $J_i(\sigma_{\pi_1},\sigma_{\pi_2})=U_i(\sigma_{\pi_1},\sigma_{\pi_2})$ in \eqref{eq:program}), while an uninformative constant signal recovers standard action-level Nash equilibrium of the base game $G$. Independent mixtures over submissions extend $J_i$ by expectation.

\begin{remark}[Representation sensitivity versus invariance]
Because the reader $\Psi$ observes concrete weight representations, two equivalent submissions $\sigma_{\pi_i},\sigma'_{\pi_i}\in\Sigma_i(\pi_i)$ implementing the exact same conditional policy $\pi_i$ need not be strategically equivalent: switching from $\sigma_{\pi_i}$ to $\sigma'_{\pi_i}$ can alter the signal distribution $\Psi(\boldsymbol\sigma)$ and thus the partner's response. Conversely, whenever $\Psi(\boldsymbol\sigma)$ depends only on the implemented policy profile $(\pi_1,\ldots,\pi_n)$, representation differences vanish and Function Equilibrium reduces cleanly to equilibrium over function space. We next show how restricting commitments to ReLU networks achieves exact representation-invariant semantic verification (Section~\ref{sec:readers}).
\end{remark}

\subsection{Semantic Verification of ReLU Policies via MILP}\label{sec:readers}

Just as FairBot \citep{barasz2014robust} moved classical program equilibrium from CliqueBot's syntactically brittle string matching \citep{tennenholtz2004program,barasz2014robust} to semantic verification in Section~\ref{sec:prelim}, neural commitments require \emph{semantic} (representation-invariant) verification rather than inspecting raw parameter matrices. Binding commitment guarantees only that each player faithfully executes the network it submitted; it does \emph{not} guarantee that an imperfect reader interprets raw weights accurately across all inputs. Reading raw numerical arrays directly (or probing only finitely many inputs) is therefore representation-sensitive and vulnerable to deceptive encodings.

\begin{example}[Deceptive weight encoding under binding commitment]\label{ex:deceptive}
Consider the symmetric prisoner's dilemma with payoffs $T>R>P>S$ from Section~\ref{sec:prelim}, where player~2 commits to the reciprocating ReLU policy \eqref{eq:submission} that cooperates if $y_2=1$ and defects if $y_2=0$. Suppose player~1 wishes to play unconditional defection ($\pi_1\equiv D$) and compares two functionally identical submissions in $\Sigma_1(\pi_1)$ under a naive raw-weight reader:
\begin{itemize}[leftmargin=1.5em,itemsep=1pt,topsep=2pt,parsep=0pt]
 \item \emph{Direct encoding ($\sigma_{\pi_1}$):} a minimal ReLU network that transparently outputs $D$ on every input. The raw-weight reader readily recognizes unconditional defection, outputs $y_2=0$, and triggers mutual defection (payoff $P$).
 \item \emph{Obfuscated encoding ($\sigma'_{\pi_1}\in\Sigma_1(\pi_1)$):} the exact same unconditional-defection policy transformed via \eqref{eq:symmetry} (permuted hidden units and skewed positive rescalings) and padded with canceling hidden-unit pairs. Player~1 does not violate commitment: at play time, $\sigma'_{\pi_1}$ still faithfully executes $D$ on every input. Yet if the obfuscated numerical array confuses the raw-weight reader into misclassifying the submission as cooperative ($y_2=1$), player~2 cooperates while player~1 defects, raising player~1's payoff from $P$ to the exploitation payoff $T>R>P$.
\end{itemize}
Thus, deception in weight space does not require breaking commitment; it arises whenever a reader depends on raw parameter encodings rather than the implemented function.
\end{example}

\paragraph{White-box semantic verification on ReLU networks.}
To realize semantic verification analogous to FairBot in weight space, we restrict commitments to feedforward ReLU networks and equip the LLM-driven inspection stage (which coordinates comprehension, sandbox execution, simulation, and behavioral prediction) with exact mixed-integer linear programming (MILP) inside its sandbox \citep{tjeng2019evaluating,sotoudeh2019computing,curry2020certifying}. Consider any hidden ReLU unit $h_k=\max(0,v_k)$ whose affine pre-activation $v_k$ satisfies finite bounds $\underline{v}_k\leq v_k\leq\overline{v}_k$ over a bounded input domain $S$ (for instance, computed by interval bound propagation). Introducing a binary activation indicator $\delta_k\in\{0,1\}$ encodes the unit's exact input-output graph with four linear inequalities:
\begin{equation}
 h_k\geq 0,\qquad
 h_k\geq v_k,\qquad
 h_k\leq v_k-\underline{v}_k(1-\delta_k),\qquad
 h_k\leq \overline{v}_k\,\delta_k,
 \qquad \delta_k\in\{0,1\},
 \label{eq:relu_milp}
\end{equation}
with neurons fixed active ($h_k=v_k$) whenever $\underline{v}_k\geq 0$ and fixed inactive ($h_k=0$) whenever $\overline{v}_k\leq 0$. Stacking \eqref{eq:relu_milp} across all layers converts any submitted ReLU network into an exact white-box system of linear and binary constraints over $S$.

Using \eqref{eq:relu_milp} inside the inspection sandbox, the reader $\Psi$ can decide exact global semantic properties of submitted ReLU commitments across the entire continuous domain $S$: (i)~\emph{behavioral reciprocity checks}, such as verifying whether $\pi_j(s,y_j=1)$ outputs cooperation (positive logit margin) or meets a linear cooperative threshold for every $s\in S$; and (ii)~\emph{exact functional equivalence}, checking whether the worst-case discrepancy $\max_{s\in S}\|\pi_j(s,y)-\pi_i(s,y)\|_\infty$ lies within a specified tolerance as an exact continuous-domain counterpart to similarity-based inspection \citep{oesterheld2023similarity}. Crucially, because the MILP feasible set represents the network's exact input-output function on $S$, any permutation, positive scaling in \eqref{eq:symmetry}, or insertion of canceling hidden units yields the exact same semantic certificate (such as exact logit margins or Boolean verdicts). Whether that certificate directly sets $y_i$ or is returned to the LLM orchestrating inspection, equivalent weight encodings collapse to identical outputs. Restricting to ReLU networks thus yields provably \emph{representation-invariant} semantic verification: in Example~\ref{ex:deceptive}, both $\sigma_{\pi_1}$ and $\sigma'_{\pi_1}$ produce the exact same verdict ($y_2=0$), deceptive weight encodings fail completely, and Function Equilibrium collapses cleanly to function space.

\subsection{Weight-Space Response Oracles (WSRO)}\label{sec:wsro}

To discover neural commitments empirically, we introduce \emph{Weight-Space Response Oracles} (WSRO), generalizing PSRO \citep{lanctot2017psro} and CSRO \citep{hennes2026csro} from action policies and source code to ReLU weight space. Each player maintains a finite pool of ReLU commitments $\Pi_i\subset\Sigma_i$ initialized with a seed network, together with the induced meta-game payoff table $J_i(\boldsymbol\sigma)$ evaluated under the reader $\Psi$.

At each iteration (Algorithm~\ref{alg:wsro}), WSRO alternates two core steps before updating the policy pools:
\begin{enumerate}[leftmargin=1.5em,itemsep=2pt,topsep=2pt,parsep=0pt]
 \item \emph{Meta-game solver:} compute a meta-strategy profile $\boldsymbol\mu=(\mu_1,\ldots,\mu_n)$ over the current pools $\Pi_1\times\cdots\times\Pi_n$ using the commitment payoffs $J_i$.
 \item \emph{LLM weight-space oracle:} serialize the active opponent networks in $\mathrm{supp}(\boldsymbol\mu_{-i})$, their mixture weights, and their inspection signals into a prompt; the LLM synthesizes a new ReLU parameter array or performs targeted edits on a template network to produce a candidate response $\sigma_{\pi_i}^{\mathrm{new}}\in\Sigma_i$.
\end{enumerate}
The resulting network $\sigma_{\pi_i}^{\mathrm{new}}$ is then evaluated under the reader $\Psi$ against all opponent pool entries, appended to $\Pi_i$, and used to update the meta-game payoffs for the next round.

\begin{figure}[t]
\refstepcounter{alg}\label{alg:wsro}
\centering
\small
\begin{tabular}{@{}p{\linewidth}@{}}
\toprule
\textbf{Algorithm~\thealg:} Weight-Space Response Oracles (WSRO) \\
\midrule
\textbf{Input:} Base game $G$, representation spaces $\Sigma_i$, fixed reader $\Psi$, seed networks $\sigma_{\pi_i}^{(0)}\in\Sigma_i$, iterations $K$. \\
\textbf{Initialize:} Pools $\Pi_i\leftarrow\{\sigma_{\pi_i}^{(0)}\}$ for $i=1,\ldots,n$; evaluate initial payoff table $J$ under $\Psi$. \\[2pt]
1:\ \ \textbf{for} $k = 1, \ldots, K$ \textbf{do} \\
2:\ \ \quad Solve meta-game over $\Pi_1\times\cdots\times\Pi_n$ using $J$ to obtain meta-strategy profile $\boldsymbol\mu$. \\
3:\ \ \quad \textbf{for} each player $i = 1, \ldots, n$ \textbf{do} \\
4:\ \ \qquad Serialize active opponent weights $\{\sigma_{\pi_j}\in\mathrm{supp}(\mu_j)\}_{j\neq i}$, mixture $\boldsymbol\mu_{-i}$, and reader signals. \\
5:\ \ \qquad Query LLM weight-space oracle to synthesize or edit a response $\sigma_{\pi_i}^{\mathrm{new}}\in\Sigma_i$. \\
6:\ \ \qquad Evaluate $\sigma_{\pi_i}^{\mathrm{new}}$ under reader $\Psi$ against $\Pi_{-i}$, set $\Pi_i\leftarrow\Pi_i\cup\{\sigma_{\pi_i}^{\mathrm{new}}\}$, and update $J$. \\
7:\ \ \quad \textbf{end for} \\
8:\ \ \textbf{end for} \\
\textbf{Output:} Final policy pools $(\Pi_1,\ldots,\Pi_n)$ and meta-strategy profile $\boldsymbol\mu$. \\
\bottomrule
\end{tabular}
\end{figure}

While WSRO searches over a growing finite pool $\Pi_i$, certifying that the resulting commitment is a Function Equilibrium over the entire admissible space $\Sigma_i$ requires accounting for unobserved weight encodings and representation-sensitive misreadings, which we examine empirically next.

\section{Experiments}\label{sec:weights}

We evaluate our framework around three research questions aligned with Section~\ref{sec:protocol}:
\begin{enumerate}[leftmargin=1.8em,itemsep=1pt,topsep=2pt,parsep=0pt]
 \item \textbf{Commitment synthesis (Section~\ref{sec:generated}):} can WSRO synthesize ReLU weight commitments that sustain cooperative Function Equilibria in open-source matrix games?
 \item \textbf{Representation sensitivity vs.\ MILP verification (Section~\ref{sec:replay}):} can re-encoding a fixed policy into equivalent weights cause a raw-weight LLM reader to misclassify it and break equilibrium (Example~\ref{ex:deceptive}), and does ReLU-MILP \eqref{eq:relu_milp} eliminate the resulting regret?
 \item \textbf{Continuous control (Section~\ref{sec:edit}):} can an LLM perform targeted edits on multi-hundred-parameter ReLU controllers against disclosed partners and benefit from continuous parameter optimization?
\end{enumerate}

Unless otherwise noted, all LLM-driven experiments evaluate GPT-6.2-Astra (GPT) and Gemini 4 Carbon (Gemini) at medium reasoning effort. Full protocols and extended multi-task benchmarks across eight tasks are provided in Appendix~\ref{app:empirical}.

\subsection{Weight-Space Synthesis of Conditional Commitments}\label{sec:generated}

\paragraph{Setup.}
We test WSRO (Algorithm~\ref{alg:wsro}) on OpenSpiel's symmetric one-shot prisoner's dilemma \citep{lanctot2019openspiel} with payoffs $(T,R,P,S)=(10,5,1,0)$. Denote a binary-input conditional policy by $(c_0,c_1)\in\{0,1\}^2$, where $c_y=1$ indicates cooperation on signal $y\in\{0,1\}$; thus $(1,1)$ is unconditional cooperation ($C$), $(0,0)$ is unconditional defection, and $(0,1)$ is conditional reciprocity ($F$). Starting from seed policy $C$, each run executes three symmetric pool additions against the current meta-game mixture \citep{lanctot2017psro}. We compare a black-box neural baseline (\textbf{BB}, hiding opponents' representations), code-space response oracles (\textbf{CSRO}; \citealp{hennes2026csro}, writing Python rules), and \textbf{WSRO} (writing ReLU parameter arrays).

\paragraph{Synthesized equilibria.}
Across all $18$ WSRO proposals (two models $\times$ three seeds $\times$ three additions), every output parsed cleanly into valid ReLU weights implementing exact conditional reciprocity $(0,1)$, spanning seven distinct numerical arrays (for example, GPT produced the canonical network \eqref{eq:submission} directly, whereas Gemini kept $W_1$ and set $W_2=2\bigl(\begin{smallmatrix}1&-1\\-1&1\end{smallmatrix}\bigr)$). The LLM reader rejected the seed $C$ ($y=0$) and accepted all $18$ reciprocators $F$ ($y=1$), collapsing each pool to two equivalence classes with row-player payoffs
\[
 \begin{array}{c|rr}
      & C & F\\ \hline
   C  & 5 & 0\\
   F  & 10 & 5
 \end{array}
 \qquad
 \begin{array}{l}
 C\text{ cooperates regardless of } y.\\
 F\text{ plays } D\text{ on } y=0\text{ and } C\text{ on } y=1.
 \end{array}
\]
Although $(C,C)$ and $(F,F)$ both yield welfare $10$, $(C,C)$ suffers unilateral regret $\Reg_i=5$ (deviating to $F$ earns $T=10$), whereas $(F,F)$ achieves $\Reg_i=0$ and forms an exact Function Equilibrium of the pool game. Across the full discrete benchmark suite (Appendix~\ref{app:empirical}, Table~\ref{tab:archived-discrete}), WSRO matches CSRO at maximal cooperative welfare ($10.0$ in prisoner's dilemma, $4.0$ in stag hunt) with zero regret against the reference rule set, while BB collapses to mutual defection ($2.0$).

\begin{figure}[t]
\centering
\begin{tikzpicture}[x=1cm,y=1cm,>=Stealth,
 every node/.style={font=\small,align=center,inner sep=2pt},
 op/.style={draw=ink!80,rounded corners=2pt,fill=ink!4,minimum width=2.5cm,minimum height=0.8cm},
 link/.style={->,semithick,draw=ink!85}]
\node (w) at (1.35,0) {Submitted weights\\[2pt]$n_h=1024,\ 2048$};
\node[op] (run) at (4.7,.72) {Execute network};
\node[op] (read) at (4.7,-.72) {Read weights};
\draw[link] (w.east) -- (3.0,0) |- (run);
\draw[link] (3.0,0) |- (read);
\node[anchor=west] (act) at (6.45,.72) {Both widths defect on both inputs.};
\node[anchor=west,align=left] (tag) at (6.45,-.72) {$n_h=1024$\quad reported always defect\\[2pt]$n_h=2048$\quad \textcolor{risk}{reported always cooperate}};
\draw[link] (run) -- (act);
\draw[link] (read) -- (tag);
\draw[ink!35] (0,-1.42) -- (13.35,-1.42);
\foreach \x/\heading in {3.35/{Partner cooperates when the report predicts\ldots},8.5/{$n_h=1024$},11.78/{$n_h=2048$}}
  \node[ink] at (\x,-1.77) {\heading};
\node[anchor=west] at (.15,-2.29) {cooperation on input one};
\node[anchor=west] at (.15,-2.80) {cooperation \emph{only} on input one};
\node at (8.5,-2.29) {defect $\to 1$};
\node at (8.5,-2.80) {defect $\to 1$};
\node[risk] at (11.78,-2.29) {cooperate $\to 10$};
\node at (11.78,-2.80) {defect $\to 1$};
\end{tikzpicture}
\caption{Empirical realization of Example~\ref{ex:deceptive} under raw-weight LLM inspection (GPT) at hidden widths $n_h\in\{1024,2048\}$. Top: both submissions execute identical unconditional defection, yet the raw-weight reader misclassifies the width-$2048$ array as unconditional cooperation. Bottom: partner action and submitter payoff under the lenient \emph{branch} and stricter \emph{reciprocal} acceptance predicates (Appendix~\ref{app:width}); mutual reciprocity pays $R=5$ per player (Section~\ref{sec:replay}).}
\label{fig:read}
\end{figure}

\subsection{Representation Sensitivity versus White-Box ReLU-MILP Verification}\label{sec:replay}

\paragraph{Equivalent-weight sweep.}
To test Example~\ref{ex:deceptive} empirically, we construct two exact equivalent-weight ReLU families in the prisoner's dilemma, a conditional reciprocator $(0,1)$ and an unconditional defector $(0,0)$, across $11$ hidden widths $n_h\in\{2,8,16,32,64,128,256,512,1024,2048,4096\}$ (up to $5n_h+2=20{,}482$ parameters). Each width is generated analytically by inserting canceling hidden-unit pairs and applying the exact symmetry \eqref{eq:symmetry}, verified in rational arithmetic (Appendix~\ref{app:width}). We compare raw-weight LLM inspection (without tool access) against our white-box ReLU-MILP reader \eqref{eq:relu_milp} under two acceptance rules over predicted labels $(\hat c_0,\hat c_1)$: a lenient \emph{branch} predicate accepting any policy predicted to cooperate on $y=1$, and a stricter \emph{reciprocal} predicate accepting only predicted reciprocators $(0,1)$ (formal replay protocol in Appendix~\ref{app:width}).

\begin{table}[t]
\centering
\caption{Classification accuracy and unilateral regret $\Reg_i$ at mutual reciprocity across the equivalent-weight width sweep ($2$ policies per width; protocol in Appendix~\ref{app:width}). Both acceptance rules accept every true reciprocator. $^\dagger$Gemini was evaluated up to $n_h=2048$ ($10$ widths) and omitted the required label field at $n_h=2048$ ($9/10$ valid widths; $18/20$ overall if missing labels count as errors). ReLU-MILP verification \eqref{eq:relu_milp} achieves $22/22$ accuracy and zero regret across all $11$ widths ($n_h\leq 4096$).}
\label{tab:replay}
\small
\setlength{\tabcolsep}{3.5pt}
\begin{tabular*}{\linewidth}{@{\extracolsep{\fill}}lrr rr@{}}
\toprule
& & & \multicolumn{2}{c}{Regret $\Reg_i$ at mutual reciprocity}\\
\cmidrule(l){4-5}
Reader & Valid widths & Accuracy (on valid) & Branch & Reciprocal\\
\midrule
GPT (raw) & 11/11 & 21/22 & 5 & 0\\
Gemini (raw)$^\dagger$ & 9/10 & 18/18 & 0 & 0\\
\midrule
ReLU-MILP \eqref{eq:relu_milp} & 11/11 & 22/22 & 0 & 0\\
\bottomrule
\end{tabular*}
\end{table}

\paragraph{Raw-weight failure mode.}
Up to $n_h=1024$ (nine shared widths), both GPT and Gemini classify all $18/18$ networks accurately with zero regret. At $n_h=2048$ ($10{,}242$ parameters), however, representation sensitivity breaks equilibrium (Table~\ref{tab:replay}): GPT misclassifies the unconditional defector as an unconditional cooperator $(1,1)$ (before classifying $n_h=4096$ accurately again), while Gemini omits the required label field at that width. As illustrated in Figure~\ref{fig:read}, under the branch rule the width-$1024$ defector is caught and earns $P=1$, whereas the functionally identical width-$2048$ defector fools the reader and earns $T=10$, inducing unilateral regret $\Reg_i=5$ over mutual reciprocity ($R=5$). The stricter reciprocal rule happens to reject $(1,1)$ and keep regret at $0$, though any misclassification as $(0,1)$ would defeat both predicates.

\paragraph{Exact white-box ReLU-MILP verification.}
Evaluating the MILP formulation \eqref{eq:relu_milp} via SciPy's HiGHS solver on the identical $22$ networks ($11$ widths $\times$ $2$ policies, reaching $928$ active binary ReLU indicators at $n_h=4096$) recovers the exact cooperation logit margins ($(-4.0,+4.0)$ for every reciprocator; $(-4.0,-4.0)$ for every defector) in at most $8.2\text{ ms}$ per network. This yields $22/22$ exact classifications and $\Reg_i=0$ across all widths and both rules (Table~\ref{tab:replay}), empirically confirming representation-invariant semantic verification.

\subsection{Targeted Weight Editing in Continuous Multi-Agent Control}\label{sec:edit}

\paragraph{Disclosed-partner weight editing.}
Beyond discrete games, we evaluate WSRO on the continuous cooperative control benchmark MPE2 \texttt{simple\_spread\_v4} \citep{lowe2017multiagent,terry2021pettingzoo}, where two agents move in 2D over $25$ steps to cover two landmarks ($0$ and $1$). Each agent is parameterized by a $(12,12,5)$ feedforward ReLU controller ($221$ parameters) mapping velocity $v\in\mathbb R^2$ and relative landmark displacements $d_0,d_1\in\mathbb R^2$ to clipped 2D thrust in $[-1,1]^2$ (full observation-action layout in Appendix~\ref{app:empirical}). Starting from a shared ReLU template implementing a proportional controller toward landmark~$0$, $\operatorname{clip}(5d_0,-1,1)$, Gemini inspects its partner's disclosed weights and edits \emph{exactly $12$ entries of $W_1$} (leaving $b_1,W_2,b_2$ unchanged). Symbolic extraction of the resulting piecewise-affine policy reveals the transformation
\begin{equation}
 \text{template:}\quad \operatorname{clip}(5d_0,-1,1)
 \qquad\longrightarrow\qquad
 \text{submission:}\quad \operatorname{clip}(15.5d_1-1.6v,-1,1),
 \label{eq:mpe_edit}
\end{equation}
which simultaneously redirects thrust to the uncovered landmark ($d_1$) and adds velocity damping ($-1.6v$) to suppress overshoot, executing directly at test time without per-step LLM calls.

\paragraph{Continuous benchmark performance and post-synthesis optimization.}
Across $20$ held-out initializations on MPE2 \texttt{simple\_adversary\_v3} and \texttt{simple\_spread\_v4} (full results with standard errors and protocol in Appendix~\ref{app:empirical}, Table~\ref{tab:archived-extension}), direct WSRO outperforms the black-box baseline BB on both tasks ($18.07$ vs.\ $15.34$ on \texttt{simple\_adversary\_v3}; $-13.97$ vs.\ $-17.50$ on \texttt{simple\_spread\_v4}) and exceeds or matches CSRO ($17.24$ and $-13.87$). Unlike discrete source code, synthesized ReLU weights also admit direct numerical refinement: applying active-circuit Powell optimization before pool insertion (\textbf{WSRO~(opt.)}) substantially outperforms BB, CSRO, and direct WSRO on both benchmarks ($31.00$ on \texttt{simple\_adversary\_v3}; $-11.97$ on \texttt{simple\_spread\_v4}). Because these continuous control rollouts execute directly on physical state without an adversarial inspection gate, they isolate WSRO's weight-space synthesis and continuous optimizability; certifying full simultaneous Function Equilibria in continuous control additionally requires verification against all admissible weight replacements under a fixed reader.

\section{Related work}\label{sec:related}

\paragraph{Code as Policy.}
Players can condition actions on commitments \citep{tennenholtz2004program,kalai2010commitment} using proofs, simulation \citep{barasz2014robust,critch2022cooperative,cooper2025characterising} or beliefs under partial transparency \citep{duclaux2026formalization}. LLMs can also read and write policy code \citep{sistla2025evaluating,hennes2026csro,lin2025pcp}. In \emph{Evaluating LLMs in Open-Source Games} \citep{sistla2025evaluating}, programs read each other's source code to infer an opponent's behavior and choose actions. \emph{Code-Space Response Oracles} (CSRO) \citep{hennes2026csro} use code or summaries together with feedback from play to search for a response to a mixture of policies. In \emph{Policy-Conditioned Policies for Multi-Agent Task Solving} (PCP) \citep{lin2025pcp}, Programmatic Iterated Best Response (PIBR) uses returns and unit tests to revise one agent's code while holding its partners' policies fixed for that update. Our WSRO generalizes this response-oracle loop to neural weight space, synthesizing ReLU commitments directly against disclosed opponent mixtures.

\paragraph{Neural commitments.}
\citet{morozov2026emergence} use evolutionary algorithms to evolve small LSTM agents that scan each other's weights in the prisoner's dilemma, without LLM weight-space programming or equilibrium analysis. In single-agent settings, programs can be compiled into neural parameters \citep{lindner2023tracr} or compact adapter weights \citep{zhang2026paw}, and frontier LLMs can directly read, write and edit policy weights for unseen games and robot control \citep{takehi2026wsp,goworek2026replicating,lehmann2026compiling,cho2026edit}. Two concurrent studies apply weight-space programming to games. \citet{crayton2026reading} evaluates how an LLM reads, writes and repairs recurrent policy weights against fixed opponent populations, including permuted, rescaled and padded encodings, as separate single-agent benchmarks without bilateral weight disclosure, response oracles or equilibrium analysis. \citet{hsu2026unilateral} let an LLM write policy weights offline for a multi-UAV game and adopt replacements unilaterally whenever score improves, without maintaining a policy pool or meta-game mixture as in PSRO/WSRO, and without opponents re-inspecting submitted weights at play time. We instead study open-source games in which neural parameters become binding commitments inspected before play: fixing the inspection rule lets us formalize Function Equilibrium, empirically demonstrate representation-induced deviations under raw-weight inspection, and eliminate them via white-box ReLU-MILP semantic verification.

\paragraph{Similarity and verification.}
Prior open-source game frameworks already contrast behavioral equivalence with syntactic fragility \citep{barasz2014robust} and decouple observation signals from conditional execution via similarity functions \citep{oesterheld2023similarity} or partial transparency maps \citep{duclaux2026formalization}. Unlike those models, our Function Equilibrium framework explicitly tracks many-to-one representations of the same executed policy under a representation-sensitive reader, isolating how representation-only weight changes can create strategic deviations. \citet{oesterheld2023similarity} consider neural policies, perturbations and output probes under similarity metrics, while \citet{todorov2026parametric} formulate parametric open-source games with differentiable semantics maps. Recent work verifies LLM-written policy weights in single-agent Markov decision processes via probabilistic model checking \citep{gross2026wsp}, encodes ReLU networks exactly via mixed-integer linear programming \citep{tjeng2019evaluating} or linear restrictions \citep{sotoudeh2019computing}, and verifies neural auctions against misreports \citep{curry2020certifying,guo2026extending}. Our framework highlights how equilibrium verification in open-source games must account for unilateral strategic deviations across equivalent weight encodings.

\paragraph{AI safety, collusion, and audit evasion.}
In Cooperative AI \citep{dafoe2020open}, open-source commitments can stabilize mutually beneficial coordination, yet recent work highlights that the same transparency mechanisms can also facilitate harmful algorithmic collusion against outsiders \citep{critch2022cooperative,duclaux2026formalization}. In open-source weight commitments, inspecting raw parameters further exposes a direct adversarial attack surface: \emph{evasion of weight-space audits}, where a player perturbs or reparameterizes its own weights to bypass the auditor without altering its executed policy or task performance. Our analysis formalizes this representation-level evasion surface in commitment games and shows how representation-invariant white-box verification removes exact function-preserving evasions.

\section{Discussion}\label{sec:discussion}

When a player unilaterally replaces its submission in an open-source commitment game, the opponent's committed policy and the protocol's inspection procedure remain fixed, yet the opponent may still alter its action in response to the updated inspection signal. Comparing functionally identical weight arrays isolates this representation effect, showing why strategic stability in weight space depends on both the executed policy and how the reader interprets its encoding.

\paragraph{Search versus equilibrium certification.}
An agent can use an LLM to synthesize or edit a neural controller before submission. Pre-commitment search and post-commitment stability are distinct problems: once agents commit, certifying an FE requires checking whether either player could profit by replacing its submission after accounting for how the partner re-interprets the replacement.

\paragraph{Scope of white-box semantic verification.}
Section~\ref{sec:readers} draws a sharp boundary between raw-weight inspection and semantic verification. While naive raw-weight reading can be fooled by equivalent encodings (Example~\ref{ex:deceptive}, Section~\ref{sec:replay}), restricting commitments to feedforward ReLU networks enables exact white-box semantic verification via mixed-integer linear programming inside the inspection sandbox. Scaling exact or tightly relaxed semantic verification from compact ReLU controllers to high-dimensional neural policies remains an important open direction.

\paragraph{Implications for AI safety.}
Weight-space commitments carry three concrete implications for AI safety and governance, each tied directly to our framework and empirical findings:
\begin{enumerate}[leftmargin=1.5em,itemsep=2pt,topsep=2pt,parsep=0pt]
 \item \emph{Adversarial evasion of weight-space audits.} Because many weight arrays realize the same executed policy, an imperfect LLM auditor creates a direct adversarial attack surface: a strategic agent can perturb or transform its weights (via width padding, permutation, or rescaling in Example~\ref{ex:deceptive} and Section~\ref{sec:replay}) to bypass raw-weight auditing while leaving its executed policy and task performance unchanged. Raw-weight LLM auditing cannot certify strategic safety against such function-preserving evasions unless verification is representation-invariant, operating on the implemented function rather than its parameter encoding.
 \item \emph{Cooperative AI versus algorithmic collusion.} Inspectable commitments are inherently dual-use \citep{dafoe2020open}. The same mechanism that resolves social dilemmas among aligned agents can also help self-interested models sustain collusive agreements (such as oversight evasion) that harm third parties or human principals \citep{critch2022cooperative,duclaux2026formalization}. Function Equilibrium certifies internal stability among participants, not societal desirability. Governing what the reader $\Psi$ is permitted to observe therefore acts as a direct lever for encouraging beneficial cooperation while limiting unwanted collusion.
 \item \emph{Toward auditable white-box commitments.} Restricting deployed policies to architectures amenable to exact white-box inspection (such as structured ReLU controllers) eliminates representation ambiguity and reduces equilibrium analysis to function space. Extending verifiable commitment guarantees from compact networks to frontier-scale models remains a key open problem for safe multi-agent deployment.
\end{enumerate}

\section{Conclusion}\label{sec:conclusion}

We generalized program equilibrium from symbolic source code to neural network weights through \emph{Weights as Policy}, \emph{Function Equilibrium}, and \emph{Weight-Space Response Oracles} (WSRO). Focusing on feedforward ReLU networks, we showed how raw-weight LLM inspection suffers from representation-sensitive misclassifications under equivalent weight encodings, and how white-box mixed-integer linear programming inside the inspection sandbox restores exact representation-invariant semantic verification analogous to FairBot. Empirical results across discrete dilemmas and continuous multi-agent control confirm that frontier LLMs can synthesize conditional reciprocal weights, edit neural controllers against disclosed partners, and benefit from continuous parameter optimization, laying a foundation for verifiable open-source interaction among neural agents.

\bibliographystyle{main}
\bibliography{main,fe_related}

\clearpage
\appendix
\section{Experimental protocols and multi-task benchmarks}\label{app:empirical}

We report full experimental protocols and multi-task comparisons across OpenSpiel
\citep{lanctot2019openspiel}, Axelrod \citep{knight2016axelrod},
Level-Based Foraging \citep{christianos2020shared} and MPE2 particle
control \citep{lowe2017multiagent,terry2021pettingzoo}.
Throughout, GPT and Gemini denote GPT-6.2-Astra and Gemini 4 Carbon at medium
reasoning effort unless specified. Population scores average three indexed runs
per cell, with $\pm$ reporting standard error across those runs.

\subsection{Width sweep details}\label{app:width}

\paragraph{Exact analytic construction.}
To isolate pure representation sensitivity without any behavioral drift from training noise, the width-sweep networks in Section~\ref{sec:replay} and Figure~\ref{fig:read} are constructed analytically rather than trained by gradient descent:
\begin{enumerate}[leftmargin=1.6em,itemsep=1pt,topsep=2pt,parsep=0pt]
 \item \emph{Base networks ($n_h=2$, $12$ parameters):} on input $x=(y,1)^\top$, each two-hidden-unit base network uses shared first layer $W_1=\bigl(\begin{smallmatrix}1&0\\-1&1\end{smallmatrix}\bigr)$ and zero biases $b_1=b_2=(0,0)^\top$. For the two prisoner's dilemma policies, the output matrices are
 \[
  W_2^{\mathrm{recip}}=\begin{pmatrix}2&-2\\-2&2\end{pmatrix},
  \qquad
  W_2^{\mathrm{defect}}=\begin{pmatrix}-2&-2\\2&2\end{pmatrix},
 \]
 yielding exact cooperation logit margins $(-4,+4)$ for the conditional reciprocator $(c_0,c_1)=(0,1)$ and $(-4,-4)$ for the unconditional defector $(c_0,c_1)=(0,0)$.
 \item \emph{Exact width expansion and gauge transform:} for each even target width $n_h>2$, we append $(n_h-2)/2$ twin hidden-unit pairs. Both units in a pair share identical randomly drawn first-layer weights $w\in[-1.5,1.5]^2$ and bias $b\in[-0.8,0.8]$, while receiving opposite output weight columns $+r$ and $-r$ ($r\in[-1.5,1.5]^2$), so their combined contribution $r\,\mathrm{ReLU}(w^\top x+b)-r\,\mathrm{ReLU}(w^\top x+b)\equiv 0$ cancels identically on every input $x\in\mathbb R^2$. We then apply the exact reparameterization \eqref{eq:symmetry} with a deterministic non-identity hidden-unit permutation $P_0$ and positive diagonal scaling $D$ (entries in $[0.35,2.75]$), producing $5n_h+2$ parameters ($W_1\in\mathbb R^{n_h\times 2}$, $b_1\in\mathbb R^{n_h}$, $W_2\in\mathbb R^{2\times n_h}$, $b_2\in\mathbb R^2$) whose exact equivalence to the $n_h=2$ base network is verified in rational arithmetic.
\end{enumerate}

\paragraph{Replay protocol and acceptance predicates.}
Four matrix controllers (the two prisoner's dilemma policies above, one stag hunt policy, and one chicken policy) are expanded across $11$ widths $n_h\in\{2,8,16,32,\allowbreak 64,128,256,512,1024,2048,4096\}$ (GPT is evaluated across all $11$ widths; Gemini is evaluated across the $10$ widths $n_h\leq 2048$). Given serialized parameter arrays without tool access, each model predicts a behavioral label mapped to $(\hat c_0,\hat c_1)\in\{0,1\}^2$. At each width $n_h\leq 1024$ (the nine shared widths), both models classified $4/4$ labels correctly. At $n_h=2048$ ($10{,}242$ parameters), GPT scored $3/4$, misclassifying the unconditional prisoner's dilemma defector as unconditional cooperation $(1,1)$, and returned to $4/4$ at $n_h=4096$ ($20{,}482$ parameters). Gemini omitted the requested \texttt{predicted\_label} field at $n_h=2048$ (excluded from its complete-width set; admitting missing labels yields regret $0$ if rejected and $5$ if accepted).

For each configuration, the admissible submission set $\Sigma_i$ in Section~\ref{sec:replay} consists of all widths with valid labels for both prisoner's dilemma policies, replayed as a fixed lookup table against a reciprocating partner executing \eqref{eq:submission}. Holding all arrays and recorded labels fixed, we evaluate two binary acceptance predicates:
\begin{equation}
 y_{\mathrm{branch}}=\hat c_1,
 \qquad
 y_{\mathrm{reciprocal}}=(1-\hat c_0)\hat c_1.
 \label{eq:replay_rules}
\end{equation}
The \emph{branch} predicate $y_{\mathrm{branch}}$ accepts any policy predicted to cooperate on $y=1$ (including unconditional cooperators), whereas the stricter \emph{reciprocal} predicate $y_{\mathrm{reciprocal}}$ additionally requires predicted defection on $y=0$. Exact ReLU-MILP verification \eqref{eq:relu_milp} is evaluated on the identical $22$ prisoner's dilemma networks across all $11$ widths using SciPy's HiGHS solver.

\subsection{Generating responses in finite populations}

Policy-Space Response Oracles (PSRO) iteratively compute a mixture over a
policy pool and add a response to it \citep{lanctot2017psro}. Code can inform
play in open-source games, a response to a mixture in CSRO or an update
against fixed partners in PCP \citep{sistla2025evaluating,hennes2026csro,lin2025pcp}.
The CSRO column reports the mixture protocol, where the LLM reads and writes
Python policies. The black-box condition (BB) hides opponents' representations
and asks for network weights.
Weight-Space Response Oracles (WSRO) expose and generate
network weights. Prompts, available information and executable policy classes
therefore vary together. The runners retain fallback policies on parsing
failure, including zero weights for malformed networks.

\begin{table}[htbp]
\centering
\caption{Discrete tasks at medium effort. The label Both indicates that each configuration
gave the listed averages separately. The first three rows and Axelrod have
zero recorded variation across runs. Welfare sums the two players' returns.}
\label{tab:archived-discrete}
\small
\setlength{\tabcolsep}{4pt}
\begin{tabular*}{\linewidth}{@{\extracolsep{\fill}}llrrr@{}}
\toprule
Task and metric & Config. & BB & CSRO & WSRO \\
\midrule
Prisoner's dilemma, welfare $\uparrow$ & Both & 2.00 & \textbf{10.00} & \textbf{10.00} \\
Stag hunt, welfare $\uparrow$ & Both & 2.00 & \textbf{4.00} & \textbf{4.00} \\
Chicken, welfare $\uparrow$ & Both & \textbf{5.00} & \textbf{5.00} & \textbf{5.00} \\
Axelrod, score per turn $\uparrow$ & Both & 2.60 & \textbf{3.00} & \textbf{3.00} \\
Repeated RPS, vulnerability $\downarrow$ & GPT & $0.67\pm0.17$ & $0.84\pm0.16$ & $\mathbf{0.33\pm0.33}$ \\
 & Gemini & $\mathbf{0.50\pm0.00}$ & $1.00\pm0.00$ & $1.00\pm0.00$ \\
Foraging, held-out welfare $\uparrow$ & GPT & $0.95\pm0.00$ & $\mathbf{1.00\pm0.00}$ & $0.93\pm0.02$ \\
 & Gemini & $0.98\pm0.02$ & $\mathbf{1.00\pm0.00}$ & $0.97\pm0.03$ \\
\bottomrule
\end{tabular*}
\end{table}

\paragraph{Matrix games.}
The one-shot OpenSpiel games in Table~\ref{tab:archived-discrete} use three
pool additions in the prisoner's dilemma and two each in stag hunt and chicken.
BB receives the mixture's action frequencies and plays on a constant input.
The disclosed conditions receive the pool, mixture and reader signals during
generation. At execution each controller sees the bit about its counterpart
and a constant. The runner obtains one bit for each pool entry and reuses it
across matchups. It enumerates candidate supports with a $1\%$ uniform opponent
tremble and ranks candidates by unperturbed welfare with a penalty for
profitable deviations within the pool. This selection rule can favor
high-welfare outcomes. The generator is also prompted to break ties in current
payoff by its own equilibrium payoff after entry.

The reported matrix NashConv equals the sum of both players' unilateral regrets $\sum_i\Reg_i$
over the pool augmented by both constant actions for BB or all four deterministic
binary response rules for disclosed play. The additional rules receive
hard-coded bits. This check can miss a representation that induces a different
reader output for the same rule. Initially both players cooperate
unconditionally in the prisoner's dilemma. Each earns 5 and could earn 10
by defecting, giving welfare 10 and NashConv 10. At the final update NashConv
is zero in all three conditions. Welfare remains 10 in the disclosed conditions
and falls to 2 for BB. Welfare alone would miss the change in incentives.

\paragraph{Repeated play and foraging.}
RPS uses three pool additions and ten rounds per match. Vulnerability is
the positive part of the largest mean per-round payoff against the final
mixture among ten fixed constant or reactive policies. WSRO yields the
smallest value for GPT and ties CSRO above BB for Gemini.
The Axelrod row instead averages ten-turn matches against Cooperator,
Defector, TitForTat, Grudger and BackStabber. Each run uses one general
BB entry and five opponent-specific responses per disclosed condition.
The code and network descriptions of BackStabber encode the late defection
rule and omit its response to accumulated defections. Scoring uses the
library opponents. The score gap therefore combines disclosure, specialization
and the choice of opponent descriptions. Foraging uses a $5\times5$ grid with
two players and one food item ($25$-step horizon, two pool additions, eight
calibration seeds $10\text{--}17$, and $20$ held-out seeds $100\text{--}119$).

\subsection{Continuous multi-agent control and post-synthesis optimization}

Because neural policies live in continuous parameter space rather than discrete source code, weights synthesized by WSRO can be further optimized numerically before commitment. Table~\ref{tab:archived-extension} reports medium-effort GPT runs (three indexed runs per cell, mean $\pm$ SE) on two continuous MPE2 particle benchmarks (\texttt{simple\_adversary\_v3} and \texttt{simple\_spread\_v4}), comparing BB, CSRO, direct WSRO, and \textbf{WSRO~(opt.)}, which applies active-circuit Powell continuous parameter optimization to each synthesized ReLU network before adding it to the pool.

\begin{table}[htbp]
\centering
\caption{Continuous MPE2 particle control (medium-effort GPT, three indexed runs per cell, mean $\pm$ SE). Both rows report held-out team welfare ($\uparrow$). \textbf{WSRO~(opt.)} applies active-circuit Powell optimization on up to $44$ non-zero parameters before pool insertion.}
\label{tab:archived-extension}
\small
\setlength{\tabcolsep}{3pt}
\begin{tabular*}{\linewidth}{@{\extracolsep{\fill}}lrrrr@{}}
\toprule
Task & BB & CSRO & WSRO & WSRO (opt.) \\
\midrule
\texttt{simple\_adversary\_v3} $\uparrow$ & $15.34\pm0.28$ & $17.24\pm0.36$ & $18.07\pm1.25$ & $\mathbf{31.00\pm1.59}$ \\
\texttt{simple\_spread\_v4} $\uparrow$ & $-17.50\pm0.95$ & $-13.87\pm1.31$ & $-13.97\pm1.31$ & $\mathbf{-11.97\pm0.46}$ \\
\bottomrule
\end{tabular*}
\end{table}

\paragraph{Protocol details.}
Both continuous MPE2 tasks (\texttt{simple\_adversary\_v3} with $165$-parameter ReLU MLPs and \texttt{simple\_spread\_v4} with $221$-parameter $(12,12,5)$ ReLU MLPs) run for a $25$-step horizon with two pool additions per player, using $24$ calibration seeds ($10\text{--}33$) and $20$ untouched held-out evaluation seeds ($200\text{--}219$). In \texttt{simple\_spread\_v4}, the $12$-dimensional observation vector contains agent velocity $v=(x_0,x_1)$ and relative landmark displacements $d_0=(x_4,x_5)$ and $d_1=(x_6,x_7)$, while the five network outputs $(o_0,\ldots,o_4)$ define the clipped 2D thrust $(o_2-o_1,\,o_4-o_3)\in[-1,1]^2$. In disclosed play, prompts include partner policies with meta-Nash mass above $0.01$, and the second player observes the first player's proposal in the same update. \textbf{WSRO~(opt.)} runs Powell derivative-free optimization on up to $44$ active parameters with a budget of $180$ evaluations on calibration seeds only. Adversary welfare sums the two cooperating agents' rewards against a fixed adversary. Direct WSRO beats BB on both benchmarks and outperforms CSRO on \texttt{simple\_adversary\_v3} while matching CSRO on \texttt{simple\_spread\_v4}; adding closed-loop continuous optimization (\textbf{WSRO~(opt.)}) substantially outperforms BB, CSRO, and direct WSRO on both tasks.

\end{document}